\documentclass[apj,twocolappendix,twocolumn]{openjournal}

\usepackage{newtxtext,newtxmath,enumitem,multirow,ctable,CJK}
\usepackage[T1]{fontenc}
\usepackage[breaklinks,color links,citecolor=blue,urlcolor=blue]{hyperref}

\usepackage[caption=false]{subfig}

\newcommand{\dhybridr}{\texttt{dHybridR}}

\def \aap  {A\&A}

\def \apjs  {ApJS}
\def \apjl  {ApJL}

\newcommand{\orcidauthor}[3]{\author{\href{http://orcid.org/#1}{#2 \openin1 Orcid-ID.png \ifeof1 \else \hskip2pt\includegraphics[width=9pt]{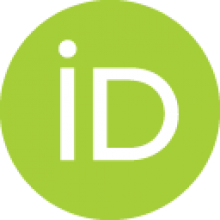}\fi}$^{#3}$}}
\shorttitle{Two Clocks at the Shock}
\shortauthors{Simon et al.}
\graphicspath{{./}{figures/}}

\begin{document}

\title{Two Clocks at the Shock: \\What is the Bottleneck for Cosmic-Ray Acceleration at Supernova Remnants?}

\begin{CJK*}{UTF8}{gbsn}

\email{* ersimon@uchicago.edu}

\orcidauthor{0000-0002-9386-630X}{Emily Simon}{1,*}
\orcidauthor{0000-0003-0939-8775}{Damiano Caprioli}{1,2}
\orcidauthor{0000-0002-2160-7288}{Colby Haggerty}{3}
\orcidauthor{0000-0002-3778-1432}{Brian Reville}{4}
\orcidauthor{0000-0002-1879-457X}{Luca Orusa}{5,6}
\orcidauthor{0000-0002-4273-9896}{Benedikt Schroer}{1,7}

\affiliation{$^{1}$Department of Astronomy and Astrophysics, University of Chicago, 5640 S Ellis Ave, Chicago, IL 60637, USA}
\affiliation{$^{2}$Enrico Fermi Institute, The University of Chicago, Chicago, IL 60637, USA}
\affiliation{$^{3}$Department of Physics and Astronomy, University of Iowa, Iowa City, IA 52242, USA}
\affiliation{$^{4}$Max-Planck-Institut f\"ur Kernphysik, Saupfercheckweg 1, Heidelberg, 69117, Germany}
\affiliation{$^{5}$Department of Astronomy and Columbia Astrophysics Laboratory, Columbia University, 538 West 120th Street, New York, NY 10027,
USA}
\affiliation{$^{6}$Department of Astrophysical Sciences, Princeton University, Princeton, NJ 08544, USA}
\affiliation{$^{7}$Leibniz-Institut f\"ur Astrophysik Potsdam, An der Sternwarte 16 14482 Potsdam}

\begin{abstract}
Whether Galactic supernova remnants (SNRs) can accelerate cosmic rays (CRs) to the PeV energies of the knee depends on how high the maximum energy $E_{\rm max}$ can climb before the shock decelerates and stalls.
The growth rate of $E_{\rm max}$ is itself set by a competition between two timescales: the time for the CR-driven streaming instability to amplify the confining magnetic field, and the time for particles to be accelerated by diffusive shock acceleration (DSA); yet these two timescales have never been measured together self-consistently.
Using hybrid (fluid electrons---kinetic ions) simulations of non-relativistic shocks, we directly measure for the first time both the growth time for the Bell instability to reach saturation $t_{\rm grow}$, and the particle acceleration time $t_{\rm acc}(E_{\rm max})$. 
For strong shocks with intermediate Mach numbers ($\lesssim 30$), the amplified turbulence reproduces the predicted fastest-growing mode, growth rate, right-handed polarization, and saturation level, while the acceleration time inferred from tracked-particle excursions is close to Bohm in the initial field. 
We find $t_{\rm grow} \gtrsim t_{\rm acc}$ at all times, with the timescales becoming comparable only at the maximum energy: $E_{\rm max}(t)$ is field-growth limited, confirming the central assumption that \citet{bell+13} used to estimate  $E_{\rm max}$ in SNRs. 
Such a scaling, which we confirm for Mach numbers in the range $\sim 5-30$, reinforces the idea that Bell-mediated SNR shocks reach at most a few hundred TeV, unless additional instabilities are found to occur at higher Mach numbers.
\end{abstract}


\section{Introduction}
\label{sec:Introduction}

The proton cosmic ray (CR) energy spectrum follows an approximately smooth power-law spectrum \citep{LHAASO25_proton}, with weak features revealed by direct measurements \citep{dampe19}, steepening at the ``knee" near several PeV.
The all-particle spectrum continues smoothly to tens of PeV with a progressively heavier composition \citep{LHAASO24}, consistent with Galactic accelerators reaching rigidities of order a few PV.
It reaches up to the extragalactic-CR transition thought to occur near the ``ankle" around $10^{18} \, \rm eV$ \citep[e.g.,][]{aloisio+14}.
Diffusive shock acceleration (DSA) in supernova remnants (SNRs) has long been the leading candidate for explaining the majority of Galactic CRs due to their ability to satisfy the required energy budget in the observed CR spectrum \citep{ginzburg-syrovatskii68}, as well as the fact that DSA can produce power-law distributions consistent with local CR measurements once energy-dependent Galactic transport is accounted for \citep{axford+77p, krymskii77, bell78a, blandford+78}. 
Despite this longstanding hypothesis, the ability of SNRs to accelerate particles to PeV energies, or beyond, has not been conclusively shown.

Observations of $\gamma$-rays from several Galactic SNRs have revealed spectral cutoffs $\lesssim10$ TeV \citep[e.g.,][]{HESS18, archambault+17} even for young and energetic remnants like Cas A \citep[e.g.,][]{MAGIC17_CasA, Cao+25}, Tycho \citep[e.g.,][]{morlino+12}, and SN1006 \citep[e.g.,][]{mcginness+26}, implying a maximum proton energy $E_{\rm max }\sim100$ TeV. 
Furthermore, analytic and population-synthesis models of CR acceleration at SNRs \citep[e.g.,][]{bell+13, cardillo+15, cristofari+22} similarly find that typical remnants reach only around $100$ TeV, limited by how quickly magnetic fields can be amplified,
attaining PeV energies only briefly during the earliest and fastest phase of expansion, and in strongly magnetized or dense circumstellar environments such as those around certain core-collapse progenitors, with slow dense winds.

For many years CRs were thought to mainly drive a resonant streaming instability \citep[e.g.,][]{kulsrud+68, skilling75a, zweibel79}. 
\citet{bell04} pointed out that the overlooked right-handed, non-resonant mode \cite[see also][]{winske+84} can potentially grow much faster than the gyro-resonant one, and to large values of $\delta B/B_0$. 
At sufficiently fast shocks \citep{bell04, amato+09}, the fastest-growing mode of the Bell instability develops initially on scales smaller than the CR gyroradius, hence leaving the CR current mostly unperturbed; the instability saturates only when the CRs run out of anisotropic momentum flux \citep{zacharegkas+24}, which typically happens when the field has been amplified to nonlinear level.
At saturation, most of the turbulence power sits at gyro-resonant scales, which facilitates more efficient particle scattering and acceleration.

\citet{bell+13} (\defcitealias{bell+13}{B$+$13}\citetalias{bell+13}, hereafter) coupled an MHD fluid code to a Vlasov-Fokker-Planck treatment of escaping CRs and found that the field-growth-limited maximum energy may reach PeV only for the fastest shocks in dense, slow circumstellar winds. 
Typical isolated remnants are not expected to accelerate CRs to the knee otherwise. 
The remnant eventually enters the Sedov-von Neumann-Taylor stage, typically after a few hundreds to thousand years \citep{taylor50, sedov59, truelove+99, vonNeumann63}, after which the shock decelerates and $E_{\rm max}$ is expected to decline even more sharply.

In this work, we use hybrid (fluid electrons---kinetic ions) particle-in-cell simulations to study the current driven by CRs that escape upstream of a shock, and the self-consistent excitation of the instabilities it triggers.
We leverage a ``faux shock" simulation method which does not explicitly include a shock-front, but instead exploits a boundary condition to imply the presence of a stationary shock outside one edge of the simulation domain. This allows us to treat non-thermal particles differently, mimicking the DSA process, while letting the thermal species escape to downstream infinity \citep[see][for details]{simon+26}.
The technique allows us to run shock-frame simulations in large computational domains and with significantly improved CR statistics at reduced computational cost.
We study the triggering and saturation of the Bell instability for intermediate-to-low Alfv\'enic Mach numbers ($M_A$), and measure simultaneously the growth time of magnetic fields and the acceleration time of CRs. 
These ingredients allow us to directly compare the growth rate of $E_{\rm max}$ against predictions introduced in \citetalias{bell+13} with implications for the maximum energy obtainable at quasi-parallel non-relativistic shocks.

The paper is organized as follows: In Section \ref{sec:bell_intro} we provide an overview of the Bell instability, in Section \ref{sec:methods} we describe the simulation methods; 
Section \ref{sec:results} contains the results, divided into the growth of fields (\ref{sec:field_growth}), the acceleration of particles in those fields (\ref{sec:particle_acceleration}), and the growth of the maximum energy in time (\ref{sec:max_energy}). We conclude in Section \ref{sec:discussion_conclusion}.

\section{The Bell Instability} \label{sec:bell_intro}

It is generally accepted that in the weak magnetic turbulence ($\sim \mu$G) of the interstellar medium (ISM), particles are unlikely to complete a sufficient number of shock crossings to achieve PeV energies before the shock decelerates \citep{lagage+83b, bell+01}. 
However, high-resolution X-ray measurements of young SNRs provide compelling evidence that magnetic fields may be tens to hundreds of times stronger than ambient ISM \citep[e.g.,][]{vink+03, uchiyama+07} in the shock vicinity. This requires an additional mechanism beyond simple shock compression.

\cite{bell04} showed that currents carried by CRs outrunning a strong shock may drive a non-resonant instability that can amplify ambient magnetic-field fluctuations to values exceeding the initial background mean value.
As CRs penetrate this medium, a compensating return current $\mathbf{J}_{\rm ret}$ is induced in the background plasma, such that the total current is fixed by Amp\`ere's law, $\mathbf{J}_{\rm CR} + \mathbf{J}_{\rm ret} = \frac{c}{4\pi} \nabla\times\mathbf{B}$.
The mean CR current is oriented along the background field such that, to lowest-order, $\mathbf{J_{\rm CR}}\parallel\mathbf{B}_0$, and $\mathbf{J}_{\rm ret} \approx -\mathbf{J}_{\rm CR}$. The net force $\mathbf{J}_{\rm ret}\times\delta\mathbf{B}$ acts on transverse perturbations, displacing the plasma and stretching the magnetic field lines.
This process increases $\delta B$ and hence the force itself, and this positive feedback loop leads to the instability.
If the CRs carry sufficient energy flux, which is typically the case for fast shocks, the unstable modes are almost purely growing and right-handed circularly polarized \citep{bell04}. 
The fastest growing mode is found on scales much smaller than the gyroradius of the current-carrying CRs.
Simulations show a linear phase of exponential growth, followed by a nonlinear phase during which magnetic-field structures grow to progressively longer wavelengths. The field strength can reach $\delta B/B_0 \gg 1$ for strong currents \citep[see for example][and references therein]{riquelme+09, gargate+10, zacharegkas+24}.

When simulating the Bell instability in kinetic simulations, one is often forced to use an artificially large CR current compared to that expected in nature to make the problem tractable. Care should be taken not to enter the two-stream instability regime \citep{niemiec+08,weidl+19a}, where saturation generally occurs at a modest level on account of anisotropic heating of the background \citep{lichko+25}.
At the low-current end, which corresponds to low Alfv\'en-Mach number shocks, the non-resonant branch becomes comparable to the resonant streaming instability, or is suppressed entirely if it falls below threshold \citep{bell04} (See also section~\ref{sec:max_energy}).
More recently, \citet{ostler+26a} showed that, if the CRs escaping far upstream of relatively slow shocks ($\lesssim $3,000 km/s) are sufficiently beam-like in momentum and pitch angle, they can drive a gyro-resonant mode that outgrows the non-resonant one;
when this happens, saturation occurs at $\delta B/B_0\sim 1$ and the highest-energy particles self-confine themselves diffusing at the Bohm rate \citep{lagage+83a}. 

In our simulations, the escaping CRs are not prescribed but rather emerge self-consistently from an isotropically injected, faux-shock-accelerated population;  whether the resonant mode contributes in this regime is not known a priori, and we assess this directly in Section~\ref{sec:field_growth}.
In our benchmark runs the Bell mode grows the fastest, but we also explore one case in which resonant and non-resonant modes are comparable. 
For the Bell instability, analytic theory predicts the fastest-growing wavelength, the growth rate, as well as the saturation level set by the transfer of anisotropic CR momentum to the background plasma \citep{zacharegkas+24}, which is expected to be reached in about 5-10 e-foldings \citep{bell04, bell+13}; 
we test these predictions in Section~\ref{sec:field_growth}.
However, an amplified field alone does not set the maximum energy. 
$E_{\max}(t)$ can rise only as fast as the slower of two processes: the growth of fields on the scales required to confine the highest-energy particles, and the scattering of particles within those fields. 
\citetalias{bell+13} postulated that field growth is the bottleneck; we measure the acceleration time in Section~\ref{sec:particle_acceleration} and compare the two timescales in Section~\ref{sec:max_energy}.

\section{Methodology} \label{sec:methods}

\begin{figure*}[ht!]
    \centering
    \includegraphics[trim= 235 5 200 5, clip=true, width=0.98\linewidth]{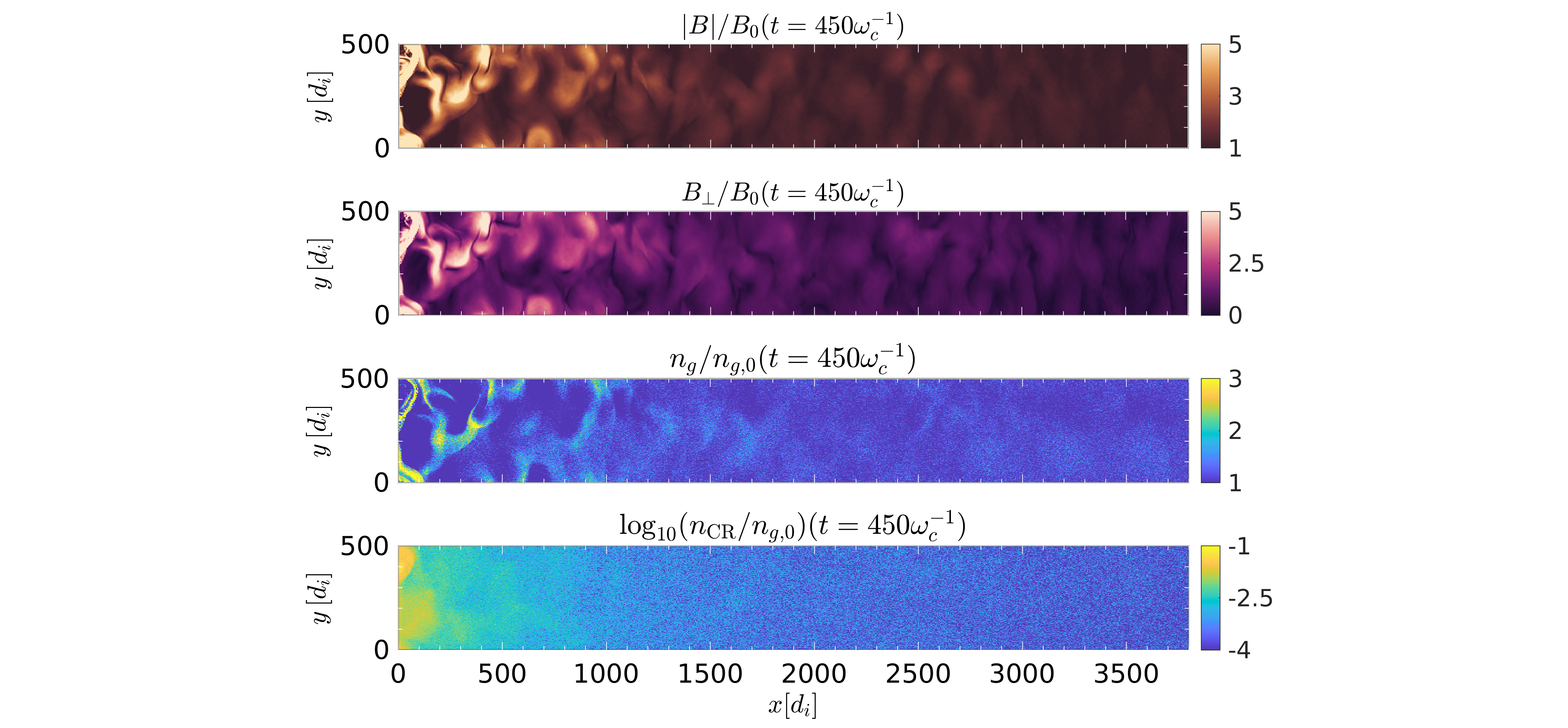}
    \caption{\textit{Top to bottom:} Total and perpendicular component of the magnetic field, density of background gas and CRs, all compared to their respective initial quantities, for Run $\mathcal{A}$ at $t=450 \, \omega_{\rm c}^{-1}$. All panels show only the first $4000 \, d_i$ closest to the shock where features are most prominent.}
    \label{fig:benchmarksMa20}
\end{figure*}

Simulating the Bell instability at a parallel shock (i.e., with normal parallel to the large-scale field $\mathbf{B}_0$) with kinetic or hybrid methods is computationally expensive: the upstream region must be sufficiently long for the magnetic-field amplification to undergo a number of e-foldings $N_{\rm efold}\gtrsim 5$, a criterion that becomes harder to satisfy as the current drops and the aforementioned growth rate decreases.
Kinetic shock simulations commonly create shocks by reflecting an upstream flow off a rigid wall \citep[e.g.,][]{winske+88,caprioli+14a}, such that the shock propagates through the box. The upstream region available for field growth thus shrinks over time.
Here we instead use the  ``faux shock'' boundary condition, described in detail in \citet{simon+26}, which allows us to run simulations in the shock frame.
The faux shock requires the density, momentum, and distribution of the injected CRs to be prescribed, and we calibrate them against traditional reflecting-wall simulations \citep[see][]{simon+26}. 
In exchange, it is significantly cheaper computationally, and because CRs are injected as a separate species, it decouples the physical CR density from the number of macroparticles used to represent it.
The physical density is fixed by this calibration ($n_{\rm CR}/n_{\rm g,0} \approx 0.01$ in reflecting-wall simulations);
with a comparable number of macroparticles per cell in both CR and thermal species, the sampling of the CR distribution improves by two orders of magnitude with a modest computational cost (note that CRs do not fill the entire simulation box).
We refer to \citet{simon+26} for a detailed description of the injection prescription and a demonstration of the consistency with reflecting-wall simulations.

All simulations in this work are run using the relativistic hybrid code \texttt{dHybridR} \citep{gargate+07,haggerty+19a, ostler+26b}. 
Our benchmark simulation has Alfv\'enic Mach number $M_A \equiv |u_1|/v_{A,0} = 26.667$, where $u_{1}$ is the upstream velocity in the shock frame, and $v_{A,0} = B_0/\sqrt{4 \pi m_i n_g}$ is the Alfv\'en velocity with $B_0$ the strength of the initial magnetic field, and $m_i$ and $n_g$ the mass and number density of ions in the thermal gas. 
The box is two-dimensional (2D) and has sizes $L_x \times L_y = 10\,000 \,d_i \times 500 \, d_i$, where $d_i \equiv v_A/\omega_{\rm c}$ is the ion skin-depth, and $\omega_{\rm c} \equiv eB_0/m_i c$ is the ion gyrofrequency with $c$ the speed of light. 
The magnetic field is initialized along the $+x$ direction, parallel to the shock normal.
The speed of light is chosen as $c=1000\, v_A$, the resolution 1.5 grid cells per $d_i$, and the numerical timestep $dt = 5\times10^{-3} \, \omega_{\rm c}^{-1}$. 
We initialize 4 macroparticles per cell for both thermal particles and CRs.
Thermal electrons are treated as adiabatic, with a polytropic index $5/3$ \citep[see][for details]{caprioli+18}.

CRs are continuously injected as an independent species from the left edge of the box, as though they are effectively scattered in the ``downstream" medium, and are returning across the shock.
We prescribe the number density, distribution, and isotropic injection momentum of this population of injected CRs, informed by traditional shock simulations.
In the case of the benchmark simulation, the initial isotropic momentum is $p_{\rm iso} = 100 mv_A$, which is a few times the thermal momentum and corresponds to 10\% of the speed of light, meaning that CRs are non-relativistic and approximately isotropic ($u_{\rm  sh}/v_{\rm iso} \approx 0.27$) at injection.
The shock compression ratio defines the probability of return for particles that interact with the faux shock and is set to  $r=4$, neglecting the backreaction of CRs and amplified turbulence \cite[e.g.][]{haggerty+20}.
The detailed parameters for all simulations can be found in Table~ \ref{table:sim_parameters}.
\begin{table*}
\centering
\begin{tabular}{|c|c|c|c|c|c|c|c}
    \hline
    Run & Description & $M_A \equiv |u_1|/v_A$  & $L_x/d_{\rm i}$ & $L_y/ d_{\rm i}$ & $\Delta x / d_{\rm i}$ & $p_{\rm iso}/{mv_{\rm A}}$ \\
    \hline
    $\mathcal{A}$ & Benchmark & $26.667$ & $10000$ & $500$ & 0.67 & 100 \\
    $\mathcal{B}$ & Low Mach number & $13.333$ & $10000$ & $300$ & 0.67 & 50 \\
    $\mathcal{C}$ & Very low Mach number & $6.667$ & $10000$ & $300$ & 0.67 & 25 \\
    \hline
\end{tabular} 
\caption{{\textnormal{List of the simulations used in this work. All runs use the faux-shock setup with
$\mathbf{B}_0$ parallel to the shock normal, with $c/v_{\rm A} = 1000$, $\Delta t \omega_{\rm c} = 0.005$, $n_{\rm CR}/n_{\rm g,0}= 0.01$, and 4 particles per cell for both thermal particles and CRs. Mach numbers are defined in the shock frame as $M_A \equiv |u_1|/v_{A,0}$. 
}}}
\label{table:sim_parameters}
\end{table*}

\section{Results} \label{sec:results}

Figure \ref{fig:benchmarksMa20} shows the results of the benchmark simulation at $t=450 \, \omega_{\rm c}^{-1}$ and demonstrates the late time evolution in a portion of the upstream.
The top two panels are the total magnetic field $|B|/B_0$ and the perpendicular components of the magnetic field $B_\perp/B_0$, respectively; their close agreement is a byproduct of the Bell instability preferentially amplifying the field along directions perpendicular to $B_0$. The third panel shows the density of the thermal gas $n_g/n_{g,0}$, where regions of high density trace regions of strong fields that surround low-density cavities. 
The final panel shows the density of CRs, which tend to fill the hollow cavities in the precursor; their overall density decreases away from the shock.

\subsection{Magnetic Field Growth}
\label{sec:field_growth}
\subsubsection{CR-driven current}

Having CRs as an independent species allows us to characterize well the local CR current;  its $x$-component comes from the first moment of their distribution in the plasma frame, or the drift velocity, $v_{\rm drift}$.
The CR current is then $J_{\rm{CR},x} = qn_{\rm CR} \langle v_{\rm drift} \rangle$, which is conveniently expressed as normalized to $q n_{g,0} v_{A,0}$:
\begin{equation}\label{eq:current}
    \tilde{J}_{\rm CR} = \frac{n_{\rm CR}}{n_{g,0}} \frac{\langle v_{\rm drift}\rangle}{v_{A,0}}.
\end{equation}

\begin{figure}
    \centering
    \includegraphics[trim= 10 0 20 8, clip=true, width=0.98\linewidth]{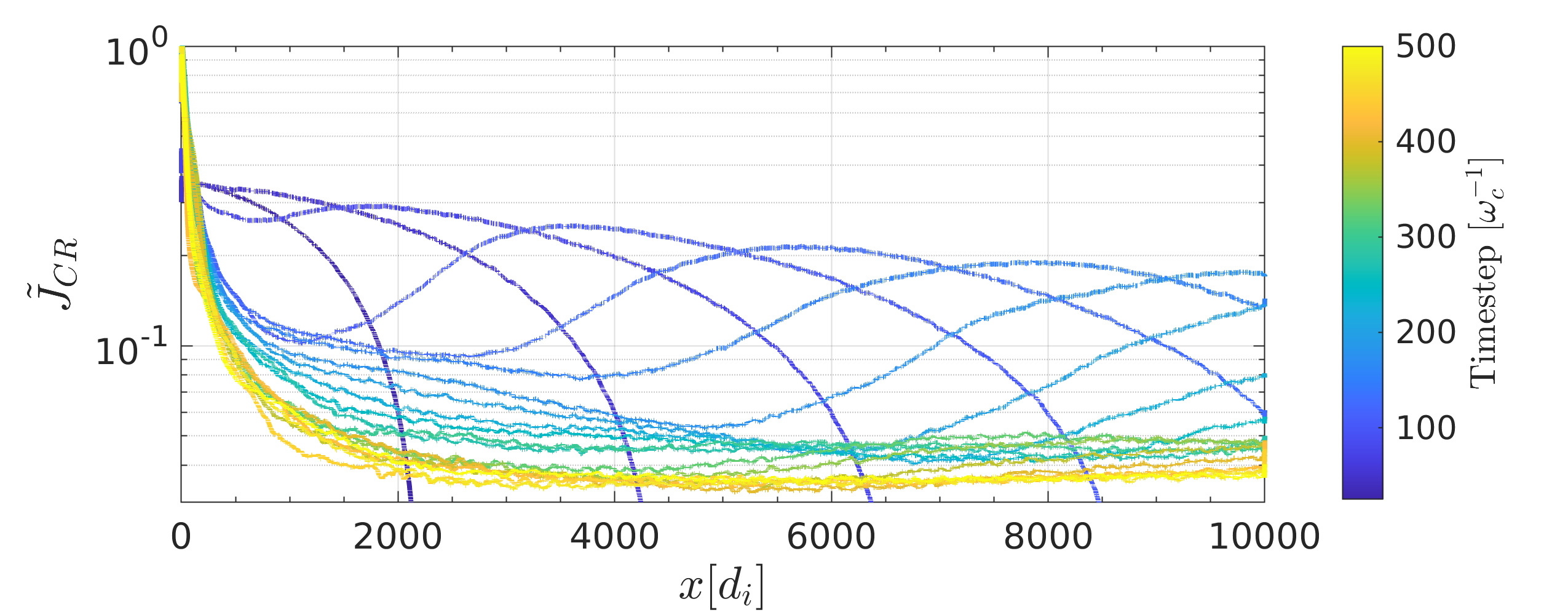}
    \caption{Normalized CR current, $\tilde{J}_{\rm CR}(x)$ (Eq.~\ref{eq:current}), as a function of time for the benchmark simulation, Run $\mathcal{A}$.}
    \label{fig:cr_current}
\end{figure}

Figure \ref{fig:cr_current} shows $\tilde{J}_{\rm CR}$, averaged along the transverse direction of the box, as a function of position in $x$. The color represents simulation time, from blue (early) to yellow (late).
Before $t\sim 115 \, \omega_{\rm c}^{-1}$, CRs have yet to permeate the entire box, while the first generations injected propagate relatively unimpeded towards the open boundary on the right side.
Later generations of CRs interact with the fluctuations in the magnetic field pre-amplified by the earlier generations, scatter, and DSA proceeds; 
this transient characteristic of the faux-shock setup is described extensively in \citet{simon+26} and was found to have no effect on the results of the simulation or the agreement with traditional kinetic shock simulations. 

Once CRs start to be confined close to the shock, the CR current reduces to the diffusive solution, as fewer particles manage to leak out of the CR precursor. 
Farther upstream, the current remains large for a longer time, since the bulk of first generation CRs are still escaping and have not yet reached the boundary; 
this transient phase gradually subsides as escape continues.
We observe in simulations that the current is preferentially carried by successively higher energy particles as time elapses.
By $t \sim 300 \omega_{\rm c}^{-1}$, the initial CR transient has left the box, and the current settles to a quasi-steady-state that peaks strongly in the first $\lesssim 500 \, d_i$, followed by a plateau in the remaining upstream.
The steady-state current arises from a balance between the growing velocity of escaping particles (because $v_{\rm drift} < c$ for the duration of the simulation), and the decreasing number of escaping particles that carry away this current; for the $p^{-4}$ spectrum of CRs which is forced by the faux-shock boundary condition, $n_{\rm CR} \propto p^{-1}$, which exactly balances $v_{\rm drift} \propto p$ in the total current. 

\subsubsection{Fastest growing modes}

In the linear regime of the Bell instability, the wavenumber of the fastest-growing mode is  \citep{bell04}:
\begin{equation}
    k_{\rm max} = \frac{2 \pi}{c} \frac{J_{\rm CR}}{B_0} = \frac{1}{2} \tilde{J}_{\rm CR} d_i^{-1}
\end{equation} 
with growth rate $\gamma_{\rm max} =k_{\rm max}\,v_A$.
A fluid element of thermal plasma entering the box from the right edge must be exposed to the CR current for a sufficiently large $N_{\rm efold}$ ($\int \gamma_{\rm max} dt = N_{\rm efold}\sim 5$ in \citetalias{bell+13}) in order to achieve saturation.
During this time, a fluid element is advected towards the shock with speed $u_1$ such that, in a steady-state current (which is a good approximation at late times in our simulations), the fields should first reach saturation at position $x_{\rm sat} \approx L_x - 5\gamma_{\rm max}^{-1} |u_1|$ where $L_x$ is the total length of the box (or the farthest upstream position to which CRs have propagated if $t<115 \, \omega_{\rm c}^{-1}$ and CRs have not yet filled the box). 
This is expected to manifest as a peak in the magnetic power spectrum at $k_{\rm max}$ over a slab of plasma centered at $x_{\rm sat}$.

\begin{figure}
    \centering
    \includegraphics[trim= 0 0 0 0, clip=true, width=0.98\linewidth]{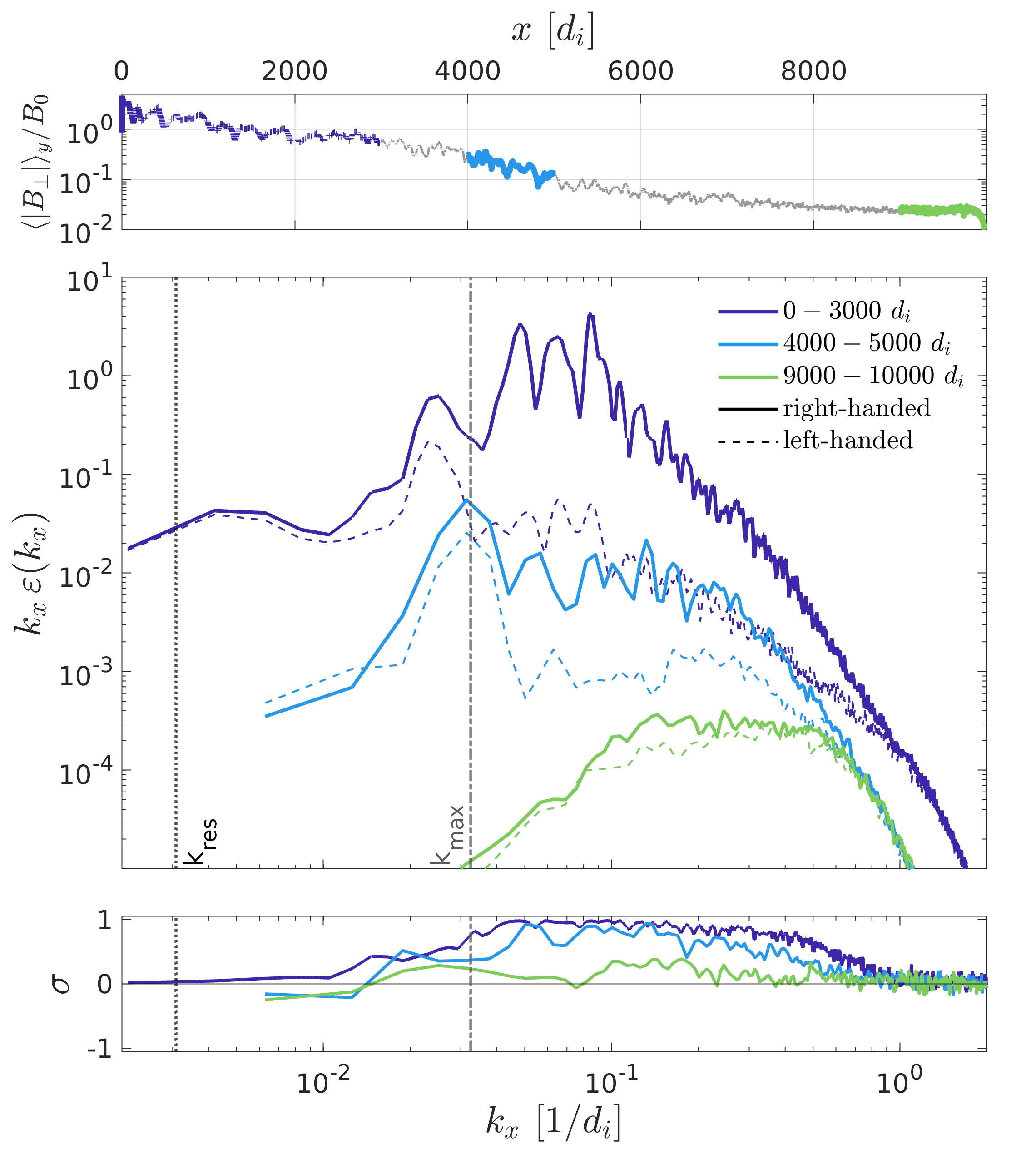}
    \caption{\textit{Top:} $y$-averaged perpendicular component of the magnetic field at $t=450 \, \omega_{\rm c}^{-1}$ with colored segments indicating slabs where the power spectrum is taken: a region where fields have not yet grown (green), and regions in the linear (blue) and nonlinear (purple) regimes of the Bell instability. \textit{Middle:} Magnetic power spectrum in selected slabs decomposed into non-resonant right-handed (solid, with $k_{\rm max}$ obtained as detailed in the text) and resonant left-handed (dashed) modes. 
    \textit{Bottom:} Mode polarization $\sigma$ in each slab: $\sigma =1$ and $-1$ correspond to right-handed (non-resonant) and  left-handed (resonant) modes, respectively, while $\sigma =0$ is unpolarized.}
    \label{fig:kmax}  
\end{figure}

Figure \ref{fig:kmax} shows the magnetic power spectrum in three separate regions at a fixed time $t=450 \, \omega_{\rm c}^{-1}$:
\textit{far upstream} where fields have not yet had time to grow (green); \textit{near} $x_{\rm sat}$, where the linear stage of the Bell instability is occurring and we expect a peak at $k_{\rm max}$ (blue); and \textit{closer to the shock}, where fields are saturating and power grows at $k_{\rm res}$ with both right-handed and left-handed modes (purple).
The top panel shows the average perpendicular component of the magnetic field along $y$ as a function of $x$, $\langle |B_{\perp}|\rangle_y/B_0$, with colored segments showing slabs where the power spectrum was taken.
The middle panel shows the power spectrum of the transverse magnetic field decomposed by circular polarization. 
Within each slab, we Fourier-transform the transverse components $\delta B_y(x)$ and $\delta B_z(x)$ (perpendicular to the mean field $\mathbf{B}_0$) along $x$. 
Each transverse cut is mean-subtracted and apodized with a Hann window $w(x)$ before transforming,
\begin{equation}
    \tilde{B}_y (k_x) = \sum_x \left[ \delta B_y (x) - \langle \delta B_y\rangle\right] w(x) e^{-ik_x x}
\end{equation}
and likewise for $\tilde{B}_z(k_x)$. 
Averaging the auto- and cross-spectra over the $750$ cells along $y$ to suppress noise, the total transverse power spectrum is $\varepsilon(k_x) = \langle |\tilde{B}_y|^2 \rangle + \langle |\tilde{B}_z|^2 \rangle $, which we plot per unit logarithmic bandwidth, $k_x \varepsilon(k_x)$, so that the peak marks the energy-carrying scale.
To isolate non-resonant (right-handed) modes, we project onto the helical basis $\tilde{B}_{\pm} = \tilde{B}_y \pm i\tilde{B}_z$, yielding right- and left-handed power spectra
\begin{equation}
    P_{R,L} = \frac{1}{2} \left[ \langle | \tilde{B}_y|^2\rangle + \langle | \tilde{B}_z|^2\rangle \mp 2\, \rm{Im} \langle \tilde{B}_y^* \tilde{B}_z\rangle \right]
\end{equation}
shown as solid and dashed curves respectively. 
The comparison between power in right- and left-handed modes is made quantitative in the bottom panel where we show the degree of circular polarization, given by the normalized reduced magnetic helicity spectrum \citep{matthaeus+82, haggerty+19p}
\begin{equation}
    \sigma (k_x) = \frac{P_R - P_L}{P_R + P_L} = \frac{-2\, \rm{Im} \langle \tilde{B}_y^* \tilde{B}_z\rangle}{\langle | \tilde{B}_y|^2\rangle + \langle | \tilde{B}_z|^2\rangle}
\end{equation}
which equals $+1$ for purely right-handed and $-1$ for purely left-handed circular polarization, and vanishes for unpolarized fluctuations. 

We find that for the farthest upstream slab (green), power is comparatively low and distributed in small-scale modes, consistent with noise in the simulation.
At the smallest scales ($k d_i \sim 1$), the plasma remains unpolarized for all slabs ($\sigma \sim 0$) with power due to thermal noise. 
This trend persists for roughly all modes for the farthest upstream slab where fields have not had time to become amplified beyond the initial noise.

For the central slab (blue) in the linear Bell regime, we see a peak in the spectrum coincident with $k_{\rm max}$ (vertical dashed line). 
Here $k_{\rm max}$ reflects the Lagrangian history of the parcel rather than its local, present-day environment: because the mode grew as this parcel first entered and advected toward the shock, we evaluate $k_{\rm max}$ from the CR current at the far upstream edge at the earlier time when the parcel entered. 
For this slab, that entry time is $t\approx 245 \omega_{\rm c}^{-1}$, where $\tilde{J}_{\rm CR} \approx 0.065$, and thus $k_{\rm max}d_i \approx 0.033$.
Right-handed, non-resonant modes dominate at $k_{\rm max}$ and all larger-$k$ (smaller scale) modes.
For both interior slabs (blue and purple), modes $k_{\rm max} \lesssim k \lesssim d_i^{-1}$ are almost completely right-handed, consistent with expectations for field growth due to the Bell instability.

The plasma in the region nearest to the shock (purple) is where the Bell instability operates in its non-linear regime, moving power via inverse cascade to modes resonant with the gyroradius of particles at $E_{\rm max}$ leading to an expected $k_{\rm res} d_i \approx \delta B/(300B_0)$. 
We take the spectrum over a wider slab ($3000 d_i$) so that power at the expected $k_{\rm res}$ can be resolved, and indeed find a secondary peak roughly coincident with $k_{\rm res}$ in $B_0$ (vertical dotted line), where $B_0 \sim \delta B$ when averaging over the $3000 d_i$ slab.
Right-handed modes still dominate at high $k$, but are roughly equal to left-handed modes at the resonant scale. 
At low-$k$ near $k_{\rm res}$ the most evolved slab (purple) shows roughly no polarization ($\sigma \sim 0$), which is consistent with isotropic turbulence at the correct scale to confine particles at $E_{\rm max}$, and is a necessary ingredient for diffusion of these particles in the precursor.

\subsubsection{Saturation}
The saturation of the Bell instability was studied in hybrid simulations by \cite{zacharegkas+24} and found to be well described by requiring that the CRs have transferred their anisotropic (free) momentum flux to the thermal plasma and the magnetic fields. 
In equations, if $v_{\rm iso}$ and $\gamma_{\rm iso}$ are the isotropic velocity and Lorentz factor of the CRs in their rest frame, and $\gamma_{\rm drift}(v_{\rm drift})$ is the Lorentz factor of the boost between the CR velocity and the thermal plasma, the normalized anisotropic momentum flux reads
\begin{equation}\label{eq:saturation}
    \xi = 2\gamma_{\rm iso} \gamma_{\rm drift} \frac{n_{\rm CR}}{n_{g,0}} \frac{v_{\rm drift}^2}{v^2_{\rm A,0}} \left( 1 + \frac{1}{3}\frac{v^2_{\rm iso}}{c^2} \right).
\end{equation}
In the non-relativistic limit, saturation is expected to occur at 
\begin{equation}\label{eq:saturation}
    \left.\frac{\delta B_\perp}{B_0}\right|_{\rm sat}\simeq \sqrt{\frac{\xi}{4}}; \quad 
    \xi \approx 2 \frac{n_{\rm CR}}{n_{g,0}} \frac{v_{\rm drift}^2}{v^2_{\rm A,0}}.
\end{equation}
This prescription is quantitatively consistent with the ansatz of \citet{bell04} in the case of a relativistic CR beam, but differs for slowly-drifting or nonrelativistic CR distributions \citep{zacharegkas+24}.

\begin{figure}
    \centering
    \includegraphics[trim= 0 0 0 0, clip=true,width=0.98\linewidth]{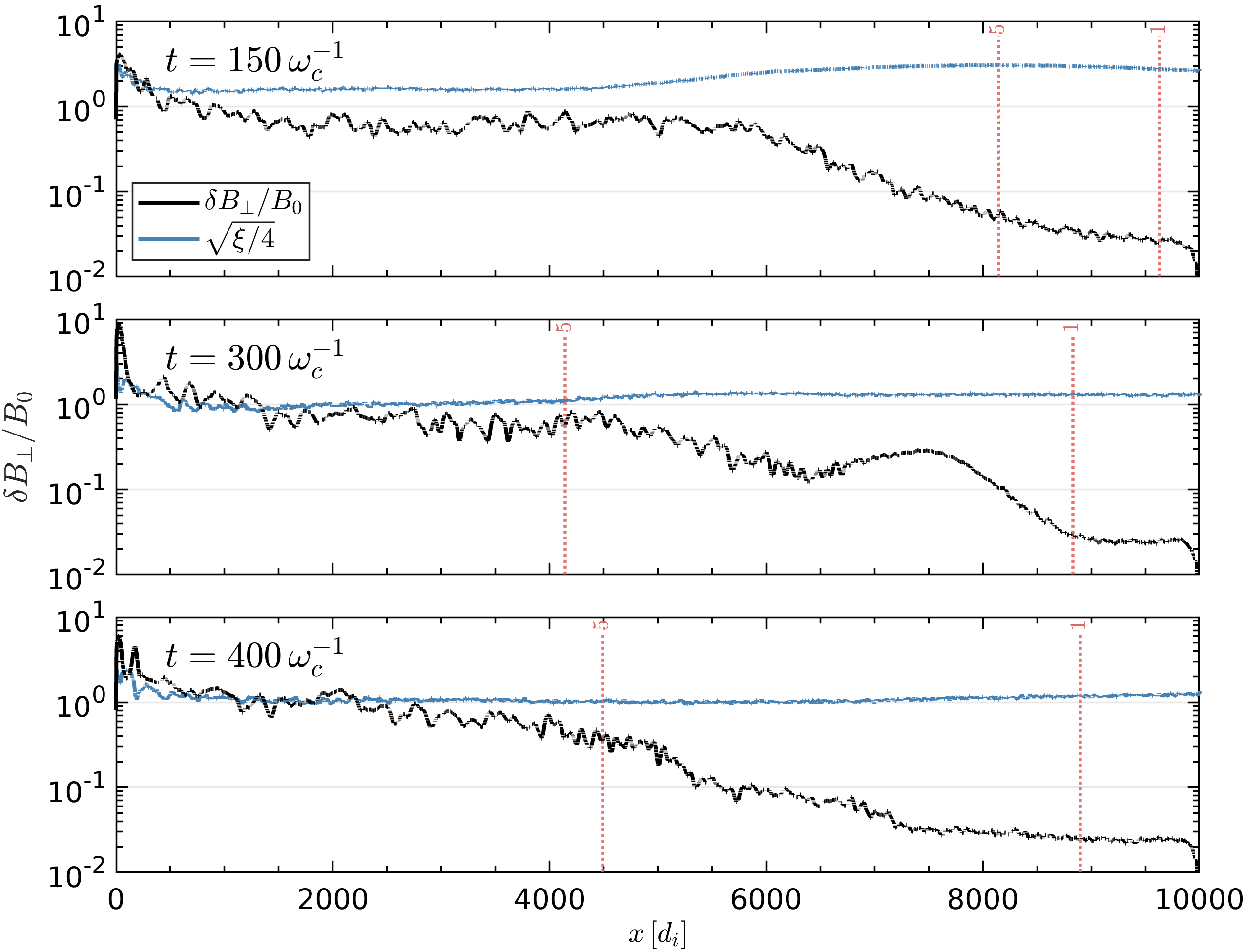}
    \caption{The perpendicular components of the amplified magnetic field $\delta B_\perp/B_0$ (black) as a function of position in the box for three timesteps of the simulation, $t=150 \, \omega_{\rm c}^{-1}$ (top), $t=300 \, \omega_{\rm c}^{-1}$ (middle), and $t=400 \, \omega_{\rm c}^{-1}$ (bottom). 
    The blue curve shows the predicted saturation of the magnetic field in  Eq.~\ref{eq:saturation}. 
    Vertical, dotted lines mark the locations where $N_{\rm efold} = 1$ and $5$,  calculated with the local current at $x=10\, 000 d_i$ and assuming the plasma advects with speed $u_1 = -26.667 v_A$.}
    \label{fig:Bsat}
\end{figure}

Figure \ref{fig:Bsat} shows the perpendicular component of the magnetic field for the benchmark simulation, $\delta B_\perp/B_0$ (black) as a function of position in the box at $t=150$, $300$, and $400 \omega_{\rm c}^{-1}$ (top, middle, and bottom panel, respectively); the value of Eq.~\ref{eq:saturation} is overlaid (blue).
In order to calculate the growth time, we take the current at $x=10^4d_i$ as representative of the current a Lagrangian fluid parcel sees while being advected from far upstream to its position.
The predicted position where the parcel would advect to after $N_{\rm efold}=1$ and 5 are  marked with vertical, dotted lines.
At $t=150 \, \omega_{\rm c}^{-1}$, the system is far from steady-state, and waves at $k_{\rm max}$ have not had enough time to grow to saturation.
By $t=300 \, \omega_{\rm c}^{-1}$, the current is nearly steady, and a mode with $k_{\rm max}$ completes a single e-folding of growth in the farthest $\sim 1100\, d_i$, after which point $\delta B_{\perp}/B_0$ begins growing until the position at which $N_{\rm efold} \approx 5-8$. 
Eventually, the magnetic amplification saturates as predicted by Eq.~\ref{eq:saturation}.

Overall, we find that the current reaches a relatively steady-state in the upstream beyond the precursor, and that the fastest-growing modes, growth timescales, and the value of the saturated magnetic fields closely match the predicted values from \cite{bell04} and \cite{zacharegkas+24}. 
While this part of the Bell mechanism is indeed upheld by our simulations, the final $E_{\rm max}(t)$ also depends upon the particles' ability to be accelerated in these fields, which we will cover in the next section.

\subsubsection{Prediction for $E_{\rm max}(t)$ if growth-limited}

If $t_{\rm grow} > t_{\rm acc}$, the time to grow the fields is a bottleneck, and the scaling for $E_{\rm max}(t)$ should follow the one calculated in \citetalias{bell+13}.
The authors express the time evolution of the rigidity $T_{\rm max} = cp_{\rm max}/e$ as:
\begin{equation}
    T_{\rm max}(t) = \frac{0.005}{c} \frac{P_{\rm CR}}{\rho u_{\rm sh}^2} \rho u_{\rm sh}^3 t \sqrt{\frac{4 \pi}{\rho}}
    \label{eq:bell_emax}
\end{equation}
where $e$ is the electric charge, $P_{\rm CR}$ is the CR pressure, $\rho$ is the density of the ISM, and $t$ is the age of the SNR. 
We recast this equation in terms of the maximum energy and in units compatible with the simulation,
\begin{equation}
    \frac{E_{\rm max}(t)}{E_{\rm sh}} = 2 \alpha \xi_{\rm cr} \frac{u_{\rm sh}}{v_A}{\omega_{\rm c} t}  
    \label{eq:emax_general}
\end{equation}
where $E_{\rm sh} = mu_{\rm sh}^2/2$ is the shock energy, $\xi_{\rm cr} \equiv P_{\rm CR}/\rho u_{\rm sh}^2 \approx 0.1$ is the CR efficiency.
The parameter $\alpha$ depends on whether the CRs are relativistic or not; in the relativistic case, 
\begin{equation}
   \alpha({\rm relativistic}) = \frac{3}{8 \Lambda N_{\rm efold}} 
   \label{eq:alpha_relativistic}
\end{equation}
where $\Lambda = \ln(p_{\rm max}/ p_{\rm min})$ and $\alpha = 0.005$ as in Eq. \ref{eq:bell_emax}. 
For a non-relativistic population of CRs, pressure and energy terms are different, leading to 
\begin{equation}
    \alpha({\rm non{\rm -}relativistic}) = \frac{3}{16}\frac{1}{N_{\rm efold}}
\end{equation}
where we have assumed that $p_{\rm min} = 0$.
We note that the full non-relativistic expression contains an additional term that becomes negligible as $p_{\rm max} \gg p_{\rm min}$ (a full derivation can be found in Appendix \ref{app:derivation_emax_NR} with final expression Eq. \ref{eq:bell_NR_full_expression}), but is appreciable for the limited range of $p$ in our simulations.
If the observed $E_{\rm max}(t)$ in simulations grows as the expressions above, it indicates that the growth rate is indeed field growth-limited, following the assumptions in \citetalias{bell+13}. 

\subsection{Particle Acceleration}
\label{sec:particle_acceleration}

The timescale for particle acceleration in DSA theory is \cite[e.g.][]{lagage+83a, lagage+83b} 
\begin{equation}
\begin{split}
t_{\rm acc}(p) &= \frac{3}{u_1-u_2}\!\left[\frac{D_1}{u_1}+\frac{D_2}{u_2}\right] \\[2pt]
&\xrightarrow{D_2/u_2\ll D_1/u_1}\; \tfrac{3r}{r-1}\tfrac{D_1(p)}{u_{\rm sh}^2}
 \;\xrightarrow{r=4}\; 4\,\tfrac{D_1(p)}{u_{\rm sh}^2}.
\end{split}
\label{eq:acc_time}
\end{equation}
where $u_{\rm sh}\equiv|u_1|$, $r=u_1/u_2$ is the compression ratio between the upstream and downstream fluid, and $D_1$ and $D_2$ are the upstream and downstream diffusion coefficients respectively. 
The first reduction drops the downstream residence time, which is numerically guaranteed by the faux-shock setup and shown to be a reasonable assumption in \citet{simon+26}. 
The second step adopts $r=4$, which is imposed by our boundary conditions.
This choice is justified because the Rankine-Hugoniot compression for the sonic Mach numbers of our runs should be $r=3.97$ and $3.88$ for $M_A=26.667$ and $13.333$, and even the $M_A=6.667$ run has $r\approx3.57$, only $\sim10\%$ below 4 and changing the coefficient by $\lesssim5\%$, while CR pressure from efficient acceleration tends to push $r$ back toward 4 \citep{haggerty+20}.
To extract the diffusion coefficient, we measure transport directly from individual particle trajectories.

\subsubsection{Tracking Particle Excursions}

\begin{figure}
    \centering
    \includegraphics[width=0.99\linewidth]{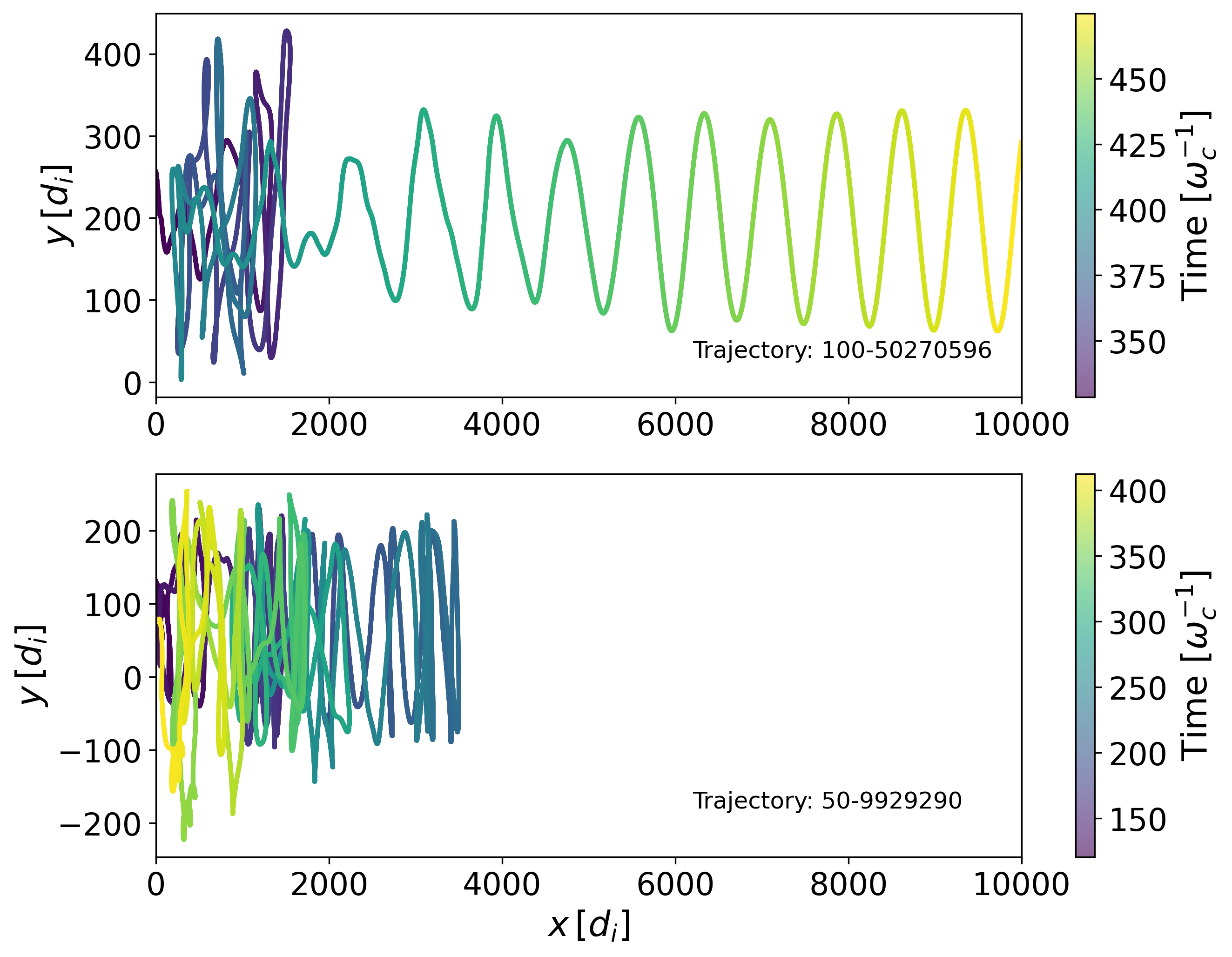}
    \caption{Trajectories over a single excursion for an escaping particle with $p \approx 175 mv_A$ (top) and a returning particle with $p \approx 100 mv_A$ (bottom) colored by time in the simulation. The faux-shock boundary condition is at $x=0 \, d_i$. Note: the periodic $y-$axis has been wrapped when appropriate for improved visibility.}
    \label{fig:particle_tracks}
\end{figure}

Using raw particle data from the benchmark simulation at time $t=350 \omega_{\rm c}^{-1}$, we selected CRs with momenta ranging from $p_{\rm min}=80 \, mv_A$ to $p_{\rm max} = 487\, mv_A$ in ten linearly spaced bins. 
Each bin was populated with $2000$ randomly drawn particles with the exception of the final two bins ($p > 406 \, mv_A$) which were populated with $524$ and $39$ particles respectively; 
the fraction of particles tracked per momentum bin is not representative of the actual spectrum, but is rather chosen to provide a statistically meaningful measure of the diffusion coefficients. 
At all $t> 0 \, \omega_{\rm c}^{-1}$, the injected population is a combination of 1) isotropic particles boosted into the shock frame, which are constantly injected with $p_{\rm iso} = 100 \, mv_A$, and 2) the byproducts of successive cycles of DSA which have been probabilistically reflected by the faux-shock and with energy change $\Delta E/E \approx u_1/c$ (or $\approx u_1/v_{\rm CR}$ in the non-relativistic case) per cycle or have scattered self-consistently off of magnetic fluctuations in the upstream.  
Two sample trajectories are shown in Figure \ref{fig:particle_tracks}, one for an escaping particle (top) and the other returning (bottom), color-coded by the time in the simulation.
The full analysis of particle trajectories and behavior will be explored in greater detail in a forthcoming paper; here we focus on extracting the diffusion coefficient and acceleration timescale of particles as a function of momentum. 

\subsubsection{The effective diffusion coefficient and acceleration time}

\begin{figure}
    \centering
    \includegraphics[width=0.99\linewidth]{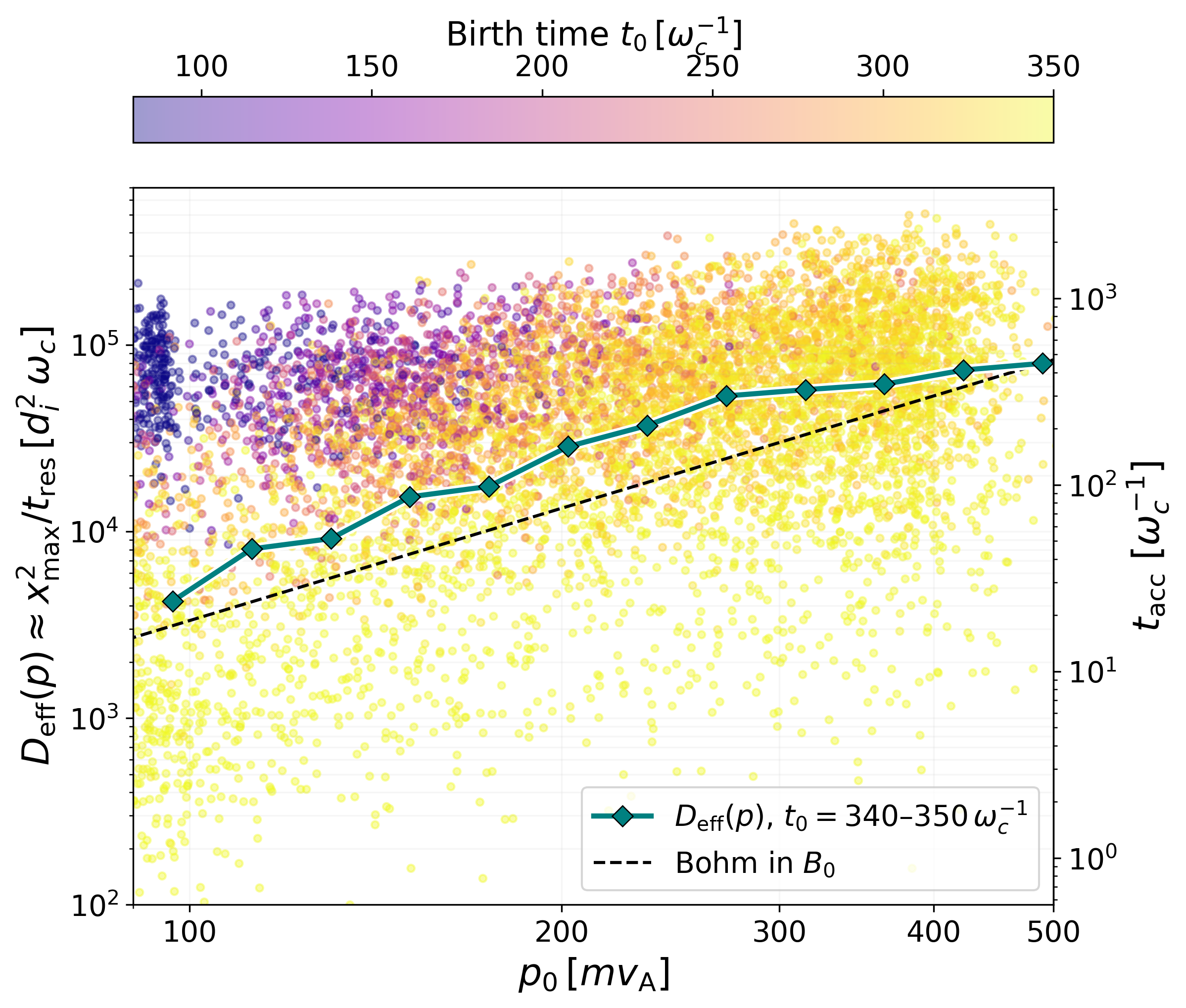}
    \caption{Effective diffusion coefficient, $D_{\rm eff} (p)$ (left axis), and acceleration time, $t_{\rm acc}(p)$ (right axis), for all returning CRs; 
    the color scale represents the time the particle was born at, $t_0$. The teal line marks $D_{\rm eff}(p)$ and $t_{\rm acc}(p)$ for a population of returning CRs born at $340 < t_0 <350 \, \omega_{\rm c}^{-1}$ compared with the prediction for Bohm scattering in $B_0$ (black dashed line).}
    \label{fig:Deff_merged}
\end{figure}

The effective diffusion coefficient experienced by the particles returning to the shock can be approximated by  
\begin{equation}
    D_{\rm eff} (p) = \frac{(\Delta x)^2}{2 \Delta t} \approx \frac{x_{\rm max}^2}{t_{\rm res}}
\end{equation}
where $x_{\rm max}$ is the maximum penetration depth per particle per excursion, and $t_{\rm res}$ is the residence time of the particle per excursion where it is assumed that $x_{\rm max}$ is reached at approximately $\frac{1}{2}t_{\rm res}$.
Figure \ref{fig:Deff_merged} shows the calculated $D_{\rm eff}$ of each particle as a function of the particles' initial momentum $p_0$, color-coded by the time the excursion began, also called the \textit{birth time}, $t_0$. 
The teal line shows the median value of $D_{\rm eff}(p)$ per bin in momentum for particles born at  $340 < t_0 <350 \, \omega_{\rm c}^{-1}$, and the dashed black line shows a comparison to $D_{\rm Bohm}(p, B_0) = r_L\,v_{\rm CR}/3 \propto p^2$ for non-relativistic particles.
Particles born at early times before significant fields develop are able to stream for large distances and consequently obtain large $x_{\rm max}$, but later generations of particles (yellow) tend to move the trend downwards to smaller $D_{\rm eff} (p)$. 

Our results show $D_{\rm eff} \gtrsim D_{\rm Bohm}$ for all bins, with the trend in $\eta \equiv D/D_{\rm Bohm}(B_0)\lesssim 2$.
This is roughly consistent with the expectations of the quasilinear theory (QLT) where $D/D_{\rm Bohm} \approx \left(B_0/\delta B \right)^2$, giving an expected $\delta B/B_0 \approx 0.7$ when averaged over all momentum bins ($\delta B/B_0 \lesssim 1$ in most of the upstream as shown in Figure \ref{fig:Bsat}).  
It is also consistent with previous hybrid simulations \citep{caprioli+14c}, and with the MHD Vlasov-Fokker-Planck simulations of \citet{reville+13}, who found that efficient CR acceleration at parallel shocks disorganizes the field into near-isotropic diffusion with coefficients approximately of order Bohm.

The acceleration timescale can then be found as in Eq. \ref{eq:acc_time} where the downstream residence time is assumed to be negligible and $u_{1}$ is approximated as uniform in $x$. 
The results for the approximate acceleration time, $t_{\rm acc}$ are shown on the right axis of Figure \ref{fig:Deff_merged}, and they directly scale with the discussion on $D_{\rm eff}$ above.

\subsubsection{Prediction for $E_{\rm max}(t)$ if acceleration-limited}

If $t_{\rm grow} < t_{\rm acc}$, the time to accelerate particles is the bottleneck which determines the rate of $E_{\rm max}(t)$.
Writing the upstream diffusion coefficient as a multiple of the Bohm value in $B_0$, $D_1 = \eta\,D_{\rm Bohm}$ and setting the acceleration time (Eq. \ref{eq:acc_time}) equal to the elapsed time, $t_{\rm acc}(p) = t$, we obtain the predicted scaling
\begin{equation}
    \frac{E_{\rm max}}{E_{\rm sh}} \approx \frac{3}{4\eta}\,{\omega_{\rm c}t}.
    \label{eq:Emax_acc}
\end{equation}
If the observed $E_{\rm max}(t)$ in simulations grows as Eq. \ref{eq:Emax_acc}, it indicates that the growth rate is particle acceleration-limited; 
the slope then sets the effective $\eta$: the more super-Bohm the diffusion, the more slowly $E_{\rm max}$ rises.

\subsection{Maximum Energy} 
\label{sec:max_energy}

\begin{figure}
    \centering
    \includegraphics[width=0.99\linewidth]{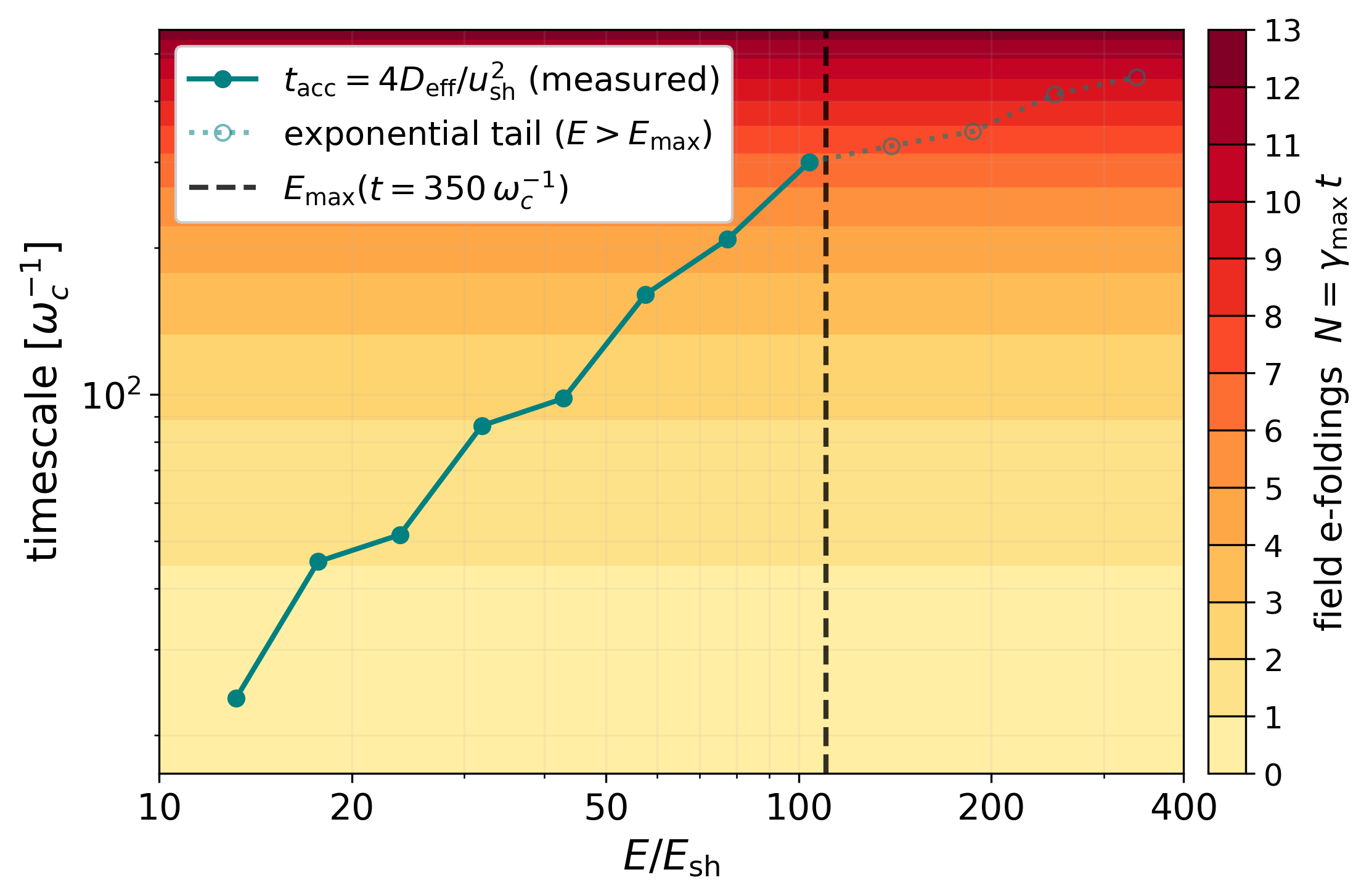}
    \caption{The acceleration time $t_{\rm acc}(E) = 4D_{\rm eff}(E)/u_{\rm sh}^2$ for particles with birth times $t_0 = 340-350 \, \omega_{\rm c}^{-1}$ (teal) compared to $t_{\rm grow}$ in a given number of e-foldings (orange color scale). The vertical black line marks $E_{\rm max}$ for CRs at $t=350 \, \omega_{\rm c}^{-1}$ in the simulation found by fitting the cutoff of the exponential of the energy spectrum. The dotted teal line and open circles represent particles taken from the exponential tail of the distribution with $E > E_{\rm max}$.}
    \label{fig:bottleneck}
\end{figure}

\begin{figure*}
    \centering
    \includegraphics[width=0.98\linewidth]{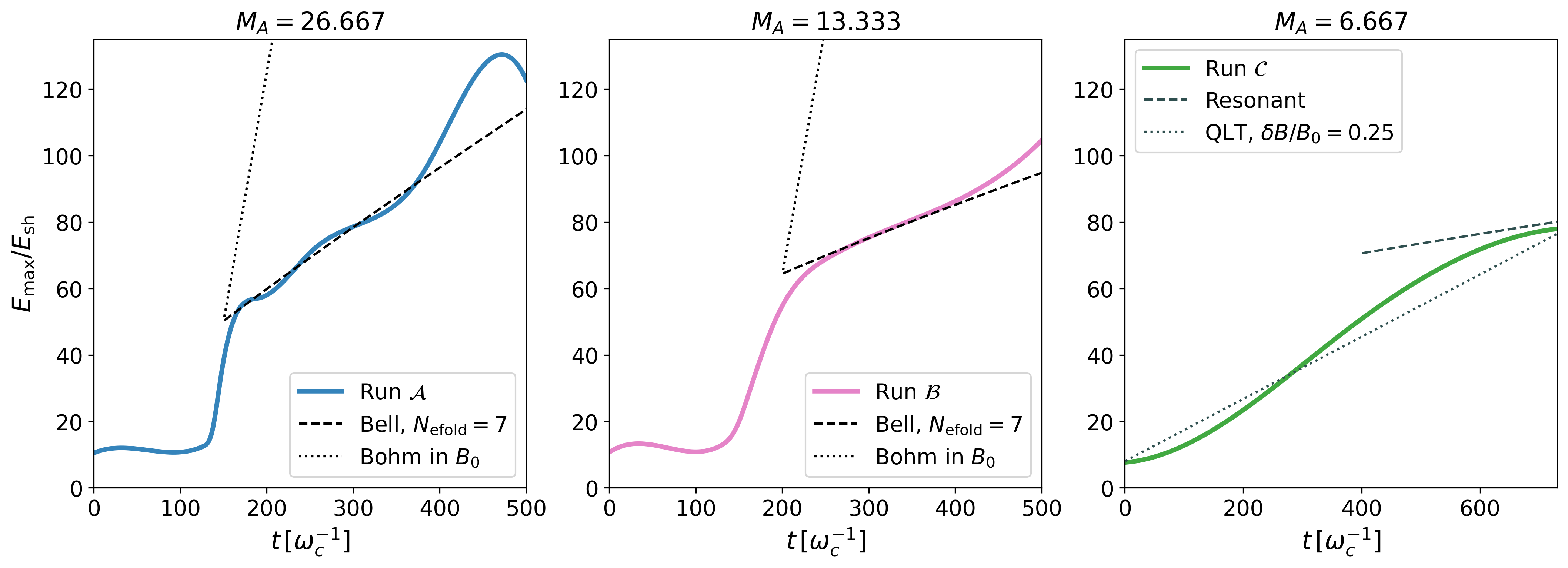}
    \caption{$E_{\rm max}$ in units of $E_{\rm sh}$ as a function of time for Runs $\mathcal{A}$, $\mathcal{B}$, and $\mathcal{C}$ (blue, pink, and green, respectively). The first two are compared to the expected growth of $E_{\rm max}$ given by \citetalias{bell+13} and in Eq. \ref{eq:emax_general} using the full non-relativistic calculation (dashed lines) assuming $N_{\rm efold} =7$. We also compare against Bohm diffusion in $B_0$ (dotted lines) to show what the scattering-limited upper bound would look like if $t_{\rm grow} < t_{\rm acc}$.
    In Run $\mathcal{C}$, we compare the expected growth of $E_{\rm max}$ given by the resonant instability and by the QLT scattering rate (Eq. \ref{eq:Emax_acc_QLT}).}
    \label{fig:Emax}
\end{figure*}

In Sections \ref{sec:field_growth} and \ref{sec:particle_acceleration} we derived two possible scalings for $E_{\rm max}(t)$, Eq. \ref{eq:emax_general} in the growth-limited case and Eq. \ref{eq:Emax_acc} in the acceleration-limited one; we now determine which scaling the simulations follow.
In Figure \ref{fig:bottleneck} we plot the measured acceleration time (teal), $t_{\rm acc} = 4D_{\rm eff}/u_{\rm sh}^2$, using $D_{\rm eff}$ from the latest-born, most reliably sampled cohort of Figure \ref{fig:Deff_merged} ($t_0= 340-350 \, \omega_{\rm c}^{-1}$).
The background color scale shows the field growth time in a given number of e-foldings, $t_{\rm grow} = N_{\rm efold}\gamma_{\rm max}^{-1}$, with $\gamma_{\rm max}^{-1}$ set by the measured far-upstream current at $t=350 \, \omega_{\rm c}^{-1}$; we find that $t_{\rm acc} < t_{\rm grow}$ as long as $N_{\rm efold} \gtrsim 7$, consistent with our findings in Figure \ref{fig:Bsat} and with the driven-current simulations of \citet{zacharegkas+24}.
The vertical black line marks $E_{\rm max}$, obtained independently from an exponential fit to the cutoff of the full (untracked) CR energy spectrum at the same time.
The dotted teal line and open circles represent particles taken from the exponential tail of the distribution with $E > E_{\rm max}$.

The finding that $t_{\rm acc} < t_{\rm grow}$ means physically that below the maximum energy, particles accelerate faster than the field can amplify; thus it is field growth, not scattering, that sets the rate at which $E_{\rm max}$ grows.
Within the regime we have investigated in our simulations, we find that $t_{\rm grow}$ is consistently $\gtrsim t_{\rm acc}$ for reasonable choices of $N_{\rm efold}$ consistent with measurements per simulation, and it is reasonable to expect that this trend will persist at even later times given that each timescale should depend linearly on $p$ once particles become relativistic ($t_{\rm acc} \propto D \propto  p$, and $t_{\rm grow} \propto n_{\rm CR}^{-1} \propto p$).
We present direct, kinetic confirmation of the assumption underlying \citetalias{bell+13}, namely that $E_{\rm max}(t)$ is field-growth limited. 
We find the same ordering, $t_{\rm grow} > t_{\rm acc}$, across every cohort and epoch we examined.
This balance is also consistent with the box size being the ultimate limiter of $p_{\rm max}$ (also see Appendix \ref{sec:convergence}). 
In a larger box, the shock would reach a larger $p_{\rm max}$ carrying a longer $t_{\rm acc}$; at the same time, a higher $p_{\rm max}$ also leads to a weaker upstream current and hence a longer $t_{\rm grow}$; the two timescales would continue to track one another as $E_{\rm max}$ grows.

Finally, in Figure \ref{fig:Emax} we compare $E_{\rm max}(t)$ measured in Runs $\mathcal{A}$ (left) and $\mathcal{B}$ (middle) to the growth-limited expectation for non-relativistic particles given $N_{\rm efold} =7$ (dashed lines) and to the expected DSA growth of $E_{\rm max}$ assuming particles undergo Bohm diffusion, $\eta = 1$, in $B_0$ (dotted lines).
Following an initial period where CRs are entering the box and seeding the first generation of fields, we see a rapid growth of $E_{\rm max}$, consistent with the rate derived from Bohm scattering in $B_0$. 
We interpret this as particles ``catching up" to the fields which confine them aggressively, causing rapid scattering and acceleration. 
Once particles reach sufficient energies to escape, the slope softens and we find close agreement with the growth-limited prediction which is roughly maintained for the duration of our runs.
We conclude that the growth of $E_{\rm max}$ has a bottleneck in the time it takes to grow fields via the Bell instability.
We note that the comparison lines for Bell and Bohm diffusion are normalized to begin at the start of the steady-growth phase and ignoring the early transient period inherent to our simulations.

At the low Mach number of Run $\mathcal{C}$ ($M_A = 6.667$), the CR current is weaker and both left- and right-handed modes at $k_{\rm max}\,r_L \sim 1$ grow at a comparable rate \citep{bell04, amato+09}.
The spectrum is therefore unpolarized, with power spread over the modes resonant with $E_{\rm max}$ across the particles' pitch-angle range, $k \sim 1/(\mu\, r_L)$ for $\mu \in (0,1]$, where $\mu$ is the cosine of the CR pitch angle. 
The condition for not being in the Bell regime can be written in terms of the CR number density ratio $n_{\rm CR}/n_g$ and the Mach number as
\begin{equation}
    \frac{n_{\rm CR}}{n_g} \lesssim \frac{1}{M_A}\frac{v_A}{v_{\rm CR}},
\end{equation}
where $v_{\rm CR} = p_{\rm iso}/m$ is the characteristic CR speed. 
For Run $\mathcal{C}$, the right-hand side is $\approx 6\times10^{-3}$; while $n_{\rm CR}/n_g \approx 10^{-2}$ at injection, this ratio persists only close to the shock; at $x\gtrsim 600\, d_i$, the measured $n_{\rm CR}/n_g \lesssim 6\times10^{-3}$, meaning the vast majority of the upstream is in the resonant regime, consistent with the left-handed polarization we measure in this simulation (See Appendix \ref{app:Ma5_power_spec}).

In this regime, the two relevant clocks are the growth time of the resonant instability and the acceleration time given by QLT diffusion. 
Unlike in the Bell regime, when $k_{\rm max}r_L\sim  1$ the fastest growing mode depends on the actual CR distribution \citep[e.g.,][]{gary+84, haggerty+19p, ostler+26a}: for quasi-isotropic, drifting distributions with $v_{\rm iso}\gg v_{\rm drift}$ left- and right-handed modes grow at a comparable rate \citep{amato+09}, while for more beam-like distributions the left-handed mode can be faster if the current is tenuous enough \citep{shalaby+21,ostler+26a}.
In the nonrelativistic regime, the ratio of the Bell to resonant growth rate   \citep{caprioli+14b} reads
$ W = \frac{\gamma_{\rm Bell}}{\gamma_{\rm res}} \simeq M_A \sqrt{n_{\rm CR}/n_{\rm g,0}} \approx 0.67,$ for the parameters of the low-$M$ run. 
Hence, the fastest resonant mode leads the Bell one modestly, and $E_{\rm max, res}(t) = E_{\rm max, Bell}(t/W)$. 
We take $N_{\rm efold} = 7$, estimated as $\ln(\delta B_{\rm sat}/\delta B_{\rm seed}) \approx \ln(10^{3}) \approx 7$ for growth from the shot-noise seed ($\delta B_0/B_0\sim\!10^{-4}$) to the measured amplitude ($\delta B/B_0\sim\!10^{-1}$), similar to the value found for Run $\mathcal{A}$.

The evolution of $E_{\rm max}$ for particles scattering in the QLT diffusion coefficient can be estimated as
\begin{equation}
    \frac{E_{\rm max}}{E_{\rm sh}} \approx \frac{3}{4}\, \left(\frac{\delta B}{B_0}\right)^2 \omega_{\rm c} t,
    \label{eq:Emax_acc_QLT}
\end{equation}
where $\delta B/B_0$ is the integrated power in modes with $k \gtrsim k_{\rm res}$, including the scales that capture resonances with pitch angle $\mu < 1$.
Estimating this over the precursor, taken as the region where $\delta B/B_0 \gtrsim 0.1$ (a length of $\approx 3000\,d_i$), we find $\delta B/B_0 \approx 0.25$. 
Comparing both clocks for Run $\mathcal{C}$ (Fig.~\ref{fig:Emax}), we see that the measured $E_{\rm max}(t)$ behaves similarly to the larger-$M$ cases, with growth switching from acceleration-limited to growth-limited.
We defer further investigations of this low-Mach number regime to future works.

\section{Discussion and Conclusions}\label{sec:discussion_conclusion}
In this work we have used faux-shock hybrid simulations to study the growth of the maximum CR energy at parallel shocks with Mach number $\lesssim 30$, measuring for the first time, in the same kinetic simulations, both of the timescales that govern $E_{\rm max}(t)$: the time for the CR-driven streaming instability to amplify the confining magnetic field, $t_{\rm grow}$, and the timescale for particles to accelerate by scattering in that field, $t_{\rm acc}$.

The field-growth side of the problem behaves as analytic theory predicts.
The CR-driven current, the fastest-growing wavenumber, the growth rate, and the saturated field strength all agree with the predictions of \citetalias{bell+13} and \cite{zacharegkas+24}, and a polarization analysis of the amplified turbulence confirms that the benchmark simulation ($M_A =26.667$) is dominated by right-handed, non-resonant modes characteristic of the Bell instability. 
On the acceleration side, we measure the transport directly from tracked particle excursions, obtaining an effective diffusion coefficient $D_{\rm eff}(p)$ and acceleration time $t_{\rm acc}(p)$, which also agree well with the analytical theory.
Comparing the two timescales directly, we find $t_{\rm grow} > t_{\rm acc}$ throughout the range we probe: particles tend to accelerate faster than the field can amplify, so it is the field-growth time that paces the rise of $E_{\rm max}$.
This is a direct, quantitative (for Mach numbers in the 10--30 range), kinetic confirmation of a central assumption of \citetalias{bell+13}, i.e., that $E_{\rm max}(t)$ is limited by the finite growth of the Bell instability.
At low Mach number ($M_A=6.667$), the evolution of  $E_{\rm max}(t)$  instead follows the QLT DSA prediction, with some indication that the bottleneck becomes the resonant instability at later times.
The main implication of these results is that, unless additional effects occur at even higher Mach number than those simulated here, typical isolated SNRs cannot push CRs beyond a few hundred TeV, as concluded in \citetalias{bell+13}.

We emphasize that the effective diffusion coefficients used in this work were an attempt to characterize particles' upstream residence and penetration into a single effective scale without explaining the detailed microphysics of the scattering. 
The tracked-particle data in fact reveal rich behavior which is interesting in its own right; we defer its full analysis to a dedicated forthcoming paper.

Our finding that $E_{\rm max}(t)$ follows the \citetalias{bell+13} scaling contrasts that of \citet{inoue+24}, who modeled a SNR expanding into the ISM with spherically-symmetric MHD equations coupled to a two-moment CR transport equation.
The authors found that the upstream field never saturates (achieving only $N_{\rm efold}\approx 1.5-2.5$), limiting $E_{\rm max}$ to $\approx 30 \, \rm{TeV}$ at 1 kyr. 
In both their work and the work presented here, the number of e-foldings available to an upstream fluid element, $N \approx \int \gamma_{\rm max} dt \propto \int J_{\rm CR} dx/u_{\rm sh}$, is set by the spatial extent of the escaping CR current. 
The discrepancy is that in our box, the far-upstream current is nearly uniform, giving $N \approx L_x \tilde{J}_{\rm CR}/(2|u_1|) \approx 7.5$ for Run $\mathcal{A}$, and $E_{\rm max}$ stalls once $|u_1|t$ exceeds $L_x$ (Appendix \ref{sec:convergence}). 
Instead in \cite{inoue+24}, escaping CRs diffuse with a prescribed diffusion coefficient, are spherically diluted, and the current falls by roughly two orders of magnitude within $\sim0.3$ pc of the shock.
How much dilution the CR current undergoes is highly uncertain: hybrid simulations show that CRs initially escape in a flux tube parallel to $\mathbf{B}_0$, and only spread as the effects of the self-generated confinement \citep[e.g.,][]{schroer+21, schroer+22}.
Unfortunately, fully kinetic calculations that can capture acceleration and escape in realistic geometry and on SNR scales are beyond the capabilities even of modern supercomputers.  

When trying to extrapolate our results to the high-Mach-number regime typical of young SNRs, there may be additional effects that are not captured in the runs discussed above. 
There, the fastest-growing Bell modes become much smaller than the gyroradii of the highest-energy particles ($\xi\gg1$), the amplified field is considerably stronger ($\delta B/B_0\gg 1$), and the CRs near $E_{\rm max}$ are ultra-relativistic. 
Additional instabilities \citep[e.g.,][]{drury+12, beresnyak+09, capanema+26}, non-stationary effects, and episodic or bursty acceleration in response to nonlinear magnetic structures in the precursor \citep[e.g.,][]{zekovic+25}, may potentially lead to a different dependence of $E_{\rm max}$ on time.
We will explore these questions in future work.

Finally, the opposite limit of low-Mach number shocks regulated by the resonant streaming instability (as our Run $\mathcal{C}$) is relevant for heliospheric accelerators, such as interplanetary shocks driven by coronal mass ejections \citep[e.g.,][]{desai+16a, mason+12} and planetary bow shocks \citep[e.g.,][]{wilson+16, turner+20, raptis+26}.
There, spacecraft observations can directly measure both the properties of the self-generated upstream turbulence and the extent of the spectra of accelerated protons and electrons, potentially providing in-situ evidence for the actual clock that controls the maximum energy achievable via DSA.

\begin{acknowledgments}
Simulations were performed on computational resources provided by the University of Chicago Research Computing Center (RCC) and the Texas Advanced Computing Center (TACC) at the University of Texas, Austin through ACCESS Maximize allocation PHY240042.
E.S. was partially supported by the NSF Graduate Research Fellowship Program under Grant No. DGE-2140001.
D.C. and E.S.~were partially supported by NASA grant 80NSSC24K0173 and NSF grants AST-2510951 and AST-2308021.
C.C.H acknowledges support from NSF grant PHY-2607293 and NSF-CAREER Grant AGS2338131.
L.O. acknowledges the support of the Multimessenger Plasma Physics Center (MPPC), NSF grants PHY2206607 and PHY2206609.
B.R. acknowledges support by the European Research Council under ERC-AdG grant PICOGAL-101019746.
\end{acknowledgments}

\vspace{5mm}
{Software: \dhybridr{} \citep{gargate+07, haggerty+19a, ostler+26b}}

\appendix
\section{Simulation Convergence} \label{sec:convergence}
In the following section, we discuss the conditions for simulating the Bell instability with emphasis on the effect on $E_{\rm max}$---direct and indirect---from various parameters we initialize.

\subsection{Horizontal box length}

We have presented results for our benchmark simulation, Run $\mathcal{A}$, out to timescales $t\lesssim 500 \, \omega_{\rm c}^{-1}$, but the simulation was extended to $t =1375 \, \omega_{\rm c}^{-1}$ to observe the long-term behavior.
We find that at $t\gtrsim 500 \, \omega_{\rm c}^{-1}$, $E_{\rm max}(t)$ ceases to increase, and instead begins to oscillate up and down slightly, hovering shy of its maximum achieved value.
The peak energy reached before the ``saturation" is $E/E_{\rm sh} \sim 150$, corresponding to a particle momentum $p_{\rm max} \sim 325 \, mv_A$. 

The measured current at late times is $\tilde{J}_{\rm CR}  \approx 0.04$, and thus the growth time of $k_{\rm max}$ is $\gamma_{\rm max}^{-1} = 1/k_{\rm max} \approx 50 \, \omega_{\rm c}^{-1}$. 
The required upstream extent for $N_{\rm efold}=5$ can be calculated as $x_{\rm sat} = 5 \gamma_{\rm max}^{-1} u_{\rm sh} \approx 6700 \, d_i$.
Assuming that the instability grows as the fields are advected from far upstream towards the shock in our finite box, this means that the magnetic field saturates at $x \approx 3300 \, d_i$.
We can compare this length with the diffusion length of particles at $p_{\rm max}$, which can be inferred from the acceleration time as discussed in Section \ref{sec:particle_acceleration}. 
We find that the diffusion length is $\lambda_{dif}(p_{\rm max}) \sim 2500 \, d_i$, which is close to the length over which the fields are saturated. 

This back-of-the-envelope calculation is used to demonstrate that the maximum energy becomes box-limited by the horizontal box size when there is no longer power residing in resonant modes in sufficiently large space to encompass the particle's diffusion length.
This should lead to an increase in particle escape (equivalently, a decrease in particle confinement), particularly of particles with $E \gtrsim E_{\rm max}$. 
Indeed, we observe the current rise after $t \gtrsim 500 \, \omega_{\rm c}^{-1}$.
However, this temporarily-enhanced current can only be maintained briefly before particles at $E_{\rm max}$ are once again confined, and the system reaches a mild oscillatory behavior around a functionally saturated $E_{\rm max}$.
Increasing dimensionality along $x$ would therefore accommodate larger diffusion lengths and slower growing fields, but it is of course more computationally demanding. 

\subsection{Resolution} 

Two considerations set the resolution required to capture the Bell instability. 
First, the grid must resolve the physical scales of the problem which are the ion skin depth $d_i$ and the range of unstable wavelengths, from the fastest growing mode $\lambda{\rm max} = 2 \pi/k_{\rm max}$ down to the small scales at which the field saturates.
Our resolution of 1.5 cells/$d_i$ resolves $\lambda{\rm max} \sim 300 d_i$ and the amplified turbulence with additional margin. 
Second, the resolution and the number of particles per cell together set the seed from which the instability grows. 
In a kinetic simulation the initial magnetic fluctuations are dominated by finite-particle (shot) noise rather than by any physical seed field, and the Bell instability amplifies this noise exponentially \citep{bell04, birdsall+91}. 
The number of e-foldings needed to reach saturation is therefore $N_{\rm efold} = \ln(\delta B_{\rm sat}/\delta B_{\rm seed})$, which depends on the seed amplitude.
Because shot noise falls with the number of particles per cell, a less noisy setup (primarily achieved by having more particles per cell, but also by finer grid spacing) produces a smaller seed and requires more e-foldings to saturate. 
Consistent with this, the growth of the instability in hybrid simulations has been found to depend more strongly on the particle count than on the grid spacing \citep[e.g.,][]{zacharegkas+24}.

This has direct consequence for our timescale comparison.
The value $N_{\rm efold} \approx 5-8$ inferred from our runs (Section \ref{sec:field_growth}, Figure \ref{fig:Bsat}) is tied to the numerical seed of our particular setup and should not be read as a universal number: a simulation with  higher-resolution or larger number of particles per cell would start with less  noise and take longer to saturate. 
Furthermore, a real SNR whose physical seed is set by the extrinsic turbulence in the ISM, may require a substantially different $N_{\rm efold}$.
However, the fact that fields grow \textit{exponentially} from the Bell instability means that we do not expect $N_{\rm efold}$ to become far from $5-10$. 

\section{Growth rate of Maximum Energy for non-relativistic CRs}
\label{app:derivation_emax_NR}

Here we derive $E_{\rm max}(t)$ in the field-growth-limited regime for a $p^{-4}$ CR spectrum, keeping the calculation general in particle velocity before specializing to the non-relativistic regime relevant to our simulations.
Taking the isotropic distribution to be a power law normalized at the upper cutoff, $f_0(p)=f_0(p_{\rm max})\,(p/p_{\rm max})^{-4}$, the CR pressure is
\begin{align}
    P_{\rm CR} &= \frac{4 \pi}{3} \int_{p_{\rm min}}^{p_{\rm max}} \frac{v}{p} (p^4 f_0(p))
     dp \\
  &= \frac{4 \pi}{3} p_{\rm max}^4 f_0(p_{\rm max}) c \int_{u_{\rm min}}^{u_{\rm max}} \frac{du}{\sqrt{1+u^2}}
\end{align}
where $u = p/mc$, and we used the identity $\gamma^2 = u^2 + 1$.
Next note that 
\begin{align}
&\int_{u_{\rm min}}^{u_{\rm max}} \frac{du}{\sqrt{1+u^2}}
=  \left. \frac{1}{2}{\ln}\left(\frac{1+v/c}{1-v/c} \right)\right|_{v_{\rm min}}^{v_{\rm max}}
\end{align}

We define:
\begin{equation}
    P_{\rm CR}=\frac{4\pi}{3}\,c\,f_0(p_{\rm max})\,p_{\rm max}^{4}\,G,
    \qquad
    G\equiv\frac{1}{2}\ln\!\left(\frac{1+v/c}{1-v/c}\right)\Bigg|_{v_{\rm min}}^{v_{\rm max}} .
    \label{eq:pressure_general}
\end{equation}

The current carried in escaping CRs is
\begin{equation}
    J_{\rm CR}=e\,u_{\rm sh}\,\pi\,p_{\rm max}^{3}\,f_0(p_{\rm max}).
    \label{eq:current_appendix}
\end{equation}

Rewriting the current in terms of the pressure gives
\begin{equation}
    J_{\rm CR}=\frac{3\,e\,u_{\rm sh}}{4\,c\,p_{\rm max}\,G}\,P_{\rm CR}.
    \label{eq:JvsP}
\end{equation}
The factor $G$ recovers both regimes: in the ultra-relativistic limit $G\to\ln(p_{\rm max}/p_{\rm min})$, returning the relativistic scaling of Eqs.~\ref{eq:emax_general} and \ref{eq:alpha_relativistic}; in the non-relativistic limit $\tfrac12\ln[(1+v/c)/(1-v/c)]\to v/c$,
so that $G\to(p_{\rm max}-p_{\rm min})/mc$ and
\begin{equation}
    J_{\rm CR}=\frac{3\,m\,e\,u_{\rm sh}}{4\,p_{\rm max}(p_{\rm max}-p_{\rm min})}\,P_{\rm CR}.
    \label{eq:Jnonrel}
\end{equation}

Then, using the condition that the field must saturate in $N_{\rm efold}$ (where $N_{\rm efold} \equiv 5$ in \citetalias{bell+13}), 
\begin{equation}
    \int J_{\rm CR} dt = 2cN_{\rm efold} \sqrt{\rho/ 4\pi}
\end{equation}

the expression becomes
\begin{equation}
    \frac{3m}{4}\frac{e u_{\rm sh}P_{\rm CR}}{p_{\rm max}  \left( p_{\rm max} - p_{\rm min}\right)} t = 2cN_{\rm efold} \sqrt{\rho/ 4\pi}.
\end{equation}

Rearranging yields,
\begin{equation}
    p_{\rm max}  \left( p_{\rm max} - p_{\rm min}\right) =  \frac{3m}{8c} \frac{1}{N_{\rm efold}} \sqrt{\frac{4\pi}{\rho}} e u_{\rm sh}P_{\rm CR}t
\end{equation}

and substituting $\sqrt{4\pi}/\rho = B/(\rho v_A)$ and $eB = mc\omega_c$ gives
\begin{equation}
    p_{\rm max}  \left( p_{\rm max} - p_{\rm min}\right) =  \frac{3m^2}{8} \frac{1}{N_{\rm efold}} \frac{u_{\rm sh}}{v_A}\frac{P_{\rm CR}}{\rho} \omega_{\rm c} t.
\end{equation}

Finally, putting the equation in terms of the shock energy $E_{\rm sh} = mu_{\rm sh}^2/2$,
\begin{equation}
    \frac{p_{\rm max}  \left( p_{\rm max} - p_{\rm min}\right)}{E_{\rm sh}} =  2 \frac{3m}{8} \frac{1}{N_{\rm efold}} \xi_{\rm CR}\frac{u_{\rm sh}}{v_A} \omega_{\rm c} t
\end{equation}
where the term ${P_{\rm CR}}/{\rho u_{\rm sh}^2}$ can be more easily written as the CR efficiency, $\xi_{\rm CR}$ with typical values $\approx 0.1$ for parallel shocks \citep{caprioli+14a}. 

In the limit where $p_{min} = 0$, we use $E = p^2/2m$,
\begin{equation}
    \frac{E_{\rm max}}{E_{\rm sh}} =  2 \frac{1}{2m} \frac{3m}{8} \frac{1}{N_{\rm efold}} \xi_{\rm CR}\frac{u_{\rm sh}}{v_A} \omega_{\rm c} t
\end{equation}
and the equation collapses to Eq. \ref{eq:emax_general}.
However, for non-negligible $p_{\rm min}$, the expression can be expanded and rearranged in terms of $p_{\rm max}$ like so
\begin{equation}
    p_{\rm max}^2 =  \frac{3m^2}{8} \frac{1}{N_{\rm efold}} \frac{u_{\rm sh}}{v_A}\frac{P_{\rm CR}}{\rho} \omega_{\rm c} t + p_{\rm min} p_{\rm max}
    \label{eq:pmax_sq}
\end{equation}
and can be solved for the positive root.
We also recall that for non-relativistic particles $E_{\rm max} = p_{\rm max}^2/2m$, so
\begin{equation}
    \frac{E_{\rm max}}{E_{\rm sh}} = \frac{p_{\rm max}^2}{2m} \frac{1}{\frac{1}{2}mu_{\rm sh}^2} = \left( \frac{p_{\rm max}}{m u_{\rm sh}} \right)^2.
    \label{eq:emax_using_pmax_sq}
\end{equation}

Substituting Eq. \ref{eq:pmax_sq} into \ref{eq:emax_using_pmax_sq}, we get 
\begin{equation}
    \frac{E_{\rm max}}{E_{\rm sh}} = \frac{3m^2}{8m^2} \frac{1}{N_{\rm efold}} \frac{u_{\rm sh}}{v_A}\frac{P_{\rm CR}}{\rho u_{\rm sh}^2} \omega_{\rm c} t + \frac{p_{\rm min} p_{\rm max}}{m^2 u_{\rm sh}^2}.
\end{equation}
The above equation can be rewritten as quadratic in $p_{\rm max}$ and solved in closed form for the positive root like so:
\begin{equation}
    p_{\rm max}^2 - p_{\rm min}p_{\rm max}-C(t) = 0
\end{equation}
where 
\begin{equation}
   C(t) = \frac{3}{8 N_{\rm efold}}\frac{u_{\rm sh}}{v_A}\xi_{\rm CR}\omega_{\rm c} tm^2 u_{\rm sh}^2 
\end{equation}
yielding the solution
\begin{equation}
    p_{\rm max} = \frac{p_{\rm min} + \sqrt{p_{\rm min}^2+4C(t)}}{2}
\end{equation}
which can be recast in terms of $E_{\rm max}/E_{\rm sh}$ as
\begin{equation}
    \frac{E_{\rm max}}{E_{\rm sh}} = \frac{p_{\rm max}^2}{2m} \frac{2}{mu_{sh}^2} = \frac{1}{4m^2 u_{\rm sh}^2} \left({p_{\rm min} + \sqrt{p_{\rm min}^2+4C(t)}}\right)^2.
    \label{eq:bell_NR_full_expression}
\end{equation}

\section{Mach 6.7 Power Spectrum}
\label{app:Ma5_power_spec}
For completeness, we include here the magnetic power spectrum for the $M_A = 6.7$ simulation, Run $\mathcal{C}$, where resonant, left-handed modes contain  power similar to, or even larger than, the right-handed modes at $\geq k_{\rm res}$ for the two interior slabs where the instabilities have had time to grow (purple and blue regions).
\begin{figure}[h]
    \centering
    \includegraphics[trim= 0 0 0 0, clip=true, width=0.98\linewidth]{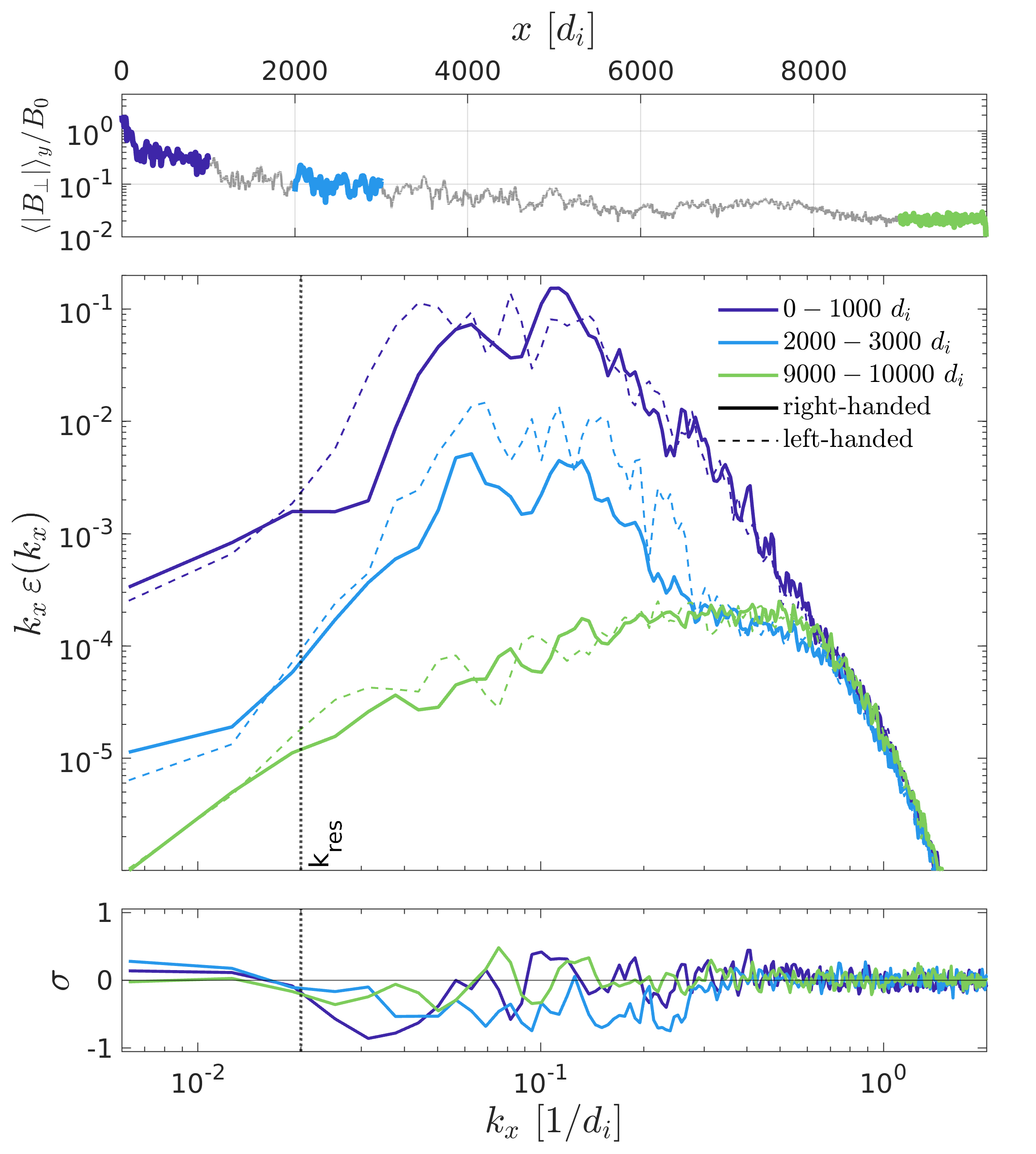}
    \caption{As in Fig.~\ref{fig:kmax} for the $M_A = 6.7$ simulation, Run $\mathcal{C}$ at $t=500 \, \omega_{\rm c}^{-1}$. Note how close to the shock significant power resides in low-$k$, left-handed modes, which resonate with CRs, especially for $\mu\lesssim 1$.}
    \label{fig:kmax_Ma5}  
\end{figure}

\end{CJK*}

\bibliographystyle{mn2e}
\bibliography{Total, Total2}

\end{document}